# Physicochemical Quality and Degradation Fingerprints of Hybrid Perovskite Solar Cells under Long-Term Dark Storage

*Ekaterina I. Marchenko* [a,b], *Natalia N. Udalova* [a], *Nikolai A. Belich* [a], *Pavel A. Ivlev* [a], *Chengyuan Wang* [a], *Yumao Li* [a], *Eugene A. Goodilin* [a,c], *and Alexey B. Tarasov* [a,c*]

[a] Faculty of Materials Science, Lomonosov Moscow State University, 119991 Moscow, Russian Federation.
[b] Faculty of eology, Lomonosov Moscow State University, 119991 Moscow, Russian Federation.
[c] Faculty of Chemistry, Lomonosov Moscow State University, 119991 Moscow, Russian Federation.
* E-mail: alexey.bor.tarasov@yandex.ru

---

We introduced a new concept of evaluation of operational stability of hybrid perovskite solar cells based on multi-parameter “radar mapping” integrating key performance indicators of the cells into a single visual and numerical profile. A systematic analysis of high-efficiency encapsulated perovskite solar cells (PSCs) aged in darkness for over two years reveals that long-term stability is fundamentally predetermined by the initial diode quality while pristine parameters of cell effectiveness, open-circuit voltage and fill factor are statistically significant predictors of PSCs stability. Highly stable devices maintained 94 % of initial efficiency with minimal parameters decay. These physical observations were formalized via machine learning standardized linear regression to build a "Stability Passport" for the devices.

---

**Keywords:** perovskite solar cells, hybrid halide perovskites, stability, degradation trends, efficiency of devices, dark storage

Over the past decade, hybrid organic–inorganic perovskite solar cells (PSCs) have achieved an unprecedented breakthrough in photovoltaics [1], reaching a certified power conversion efficiency (PCE) of over 26% [2]. The combination of exceptional optoelectronic properties, such as a high absorption coefficient, long diffusion lengths of charge carriers and a tunable bandgap, makes them the most promising alternative to traditional silicon-based technologies [3]. However, despite these remarkable efficiencies, insufficient long-term stability remains the critical obstacle to their large-scale applications [4].

Perovskite layers exhibit high sensitivity to moisture, oxygen, ultraviolet radiation, and thermal stress, which leads to chemical degradation and a subsequent loss of device functionality [5–9].To systematize stability research, the international community established the International Summit on Organic Photovoltaic Stability (ISOS) protocols, which were recently adapted for perovskite-based devices [10]. Specifically, the ISOS-D (Dark storage) protocols focus on "dark" degradation, allowing for an evaluation of the fundamental chemical and structural stability of the materials without the photo-induced processes.

A profound understanding of degradation mechanisms requires a detailed analysis of the current–voltage (*J-V*) characteristics dynamics during the storage. Key indicators of “device health” include either PCE or parameters defining the *J-V* curve shape: open-circuit voltage ($V_{oc}$), short-circuit current density ($J_{sc}$), and fill factor (*FF*). Furthermore, monitoring changes in series ($R_s$) and shunt ($R_{sh}$) resistances during the aging process allows for the localization of defects emerging at the interfaces or within the perovskite bulk [11]. Additionally, the presence of a *J-V* hysteresis index (*HI*), primarily driven by ion migration, serves as a crucial marker of structural instability [12] .

This work first presents a comprehensive approach to the "device passports" of hybrid perovskite solar cells. We investigate a series of 50 encapsulated samples with initial PCE more than 15 % over an extended period following the ISOS-D protocols, utilizing “radar parameter mapping” and statistical correlation analysis. Our methodology enables the visualization of each physical parameter's contribution to the overall device degradation and identifies the most vulnerable components within a given solar cell architecture.

All the analyzed data were chosen from series of $(MA_{0.019},Cs_{0.05},FA_{0.931})Pb(I_{0.98},Br_{0.02})_3$ perovskites known to be one of the most perspective mixed-cation and mixed-anion composition with superior efficiency and relatively high stability [‡] [13]. All devices analyzed in this study have a *p-i-n* (inverted) architecture and functional layer sequence like ITO (indium-tin oxide)/PTAA (poly[bis(4-phenyl)(2,4,6-trimethylphenyl)amine) /$(MA_{0.019},Cs_{0.05},FA_{0.931})Pb(I_{0.98},Br_{0.02})_3$ with 30 mol.% MACl excess/ $C_{60}$/BCP/Cu/encapsulation material/encapsulation glass and were fabricated following an identical device fabrication protocol. After fabrication, all the devices were encapsulated according to the methodology described in [14] and were exposed to dark storage at 25 °C according to the ISOS-D protocol with regular measurement of *J-V* curves by standardized solar simulators with a global horizontal irradiance spectrum and light power density of 100 mW/$cm^2$ (AM1.5G) [10].

The choice of a dataset comprising 50 identical devices is critical for establishing the statistical reliability of our findings. While many reports in the literature rely on smaller batches (typically 5–10 samples) [10,15,16], such a limited scale often fails to capture the true distribution of failure modes, leading to over-optimistic stability data. In our study, the dataset of 50 encapsulated PSCs provided a sufficient statistical basis to distinguish between systematic trends and stochastic outliers. To ensure a reliable characterization of long-term degradation kinetics, the photovoltaic parameters of all fabricated devices were monitored systematically over a 2-year dark storage period. Instead of traditional relying on a baseline and a final measurement, we collected and analyzed advanced data for each solar cell including comprehensive J–V testing over 6-month intervals thus yielding 4 complete operational data points per device, including the pristine state. The characteristic $T_{80}$ lifetime metrics were subsequently extracted from these multi-point kinetic aging profiles via non-linear interpolation to eliminate errors inherent to standard two-point linear extrapolations.

---

[‡] $(FA_{0.98}MA_{0.02})_{0.95}Cs_{0.05}Pb(I_{0.98}Br_{0.02})_3$ films were prepared from stoichiometric precursor solutions of formamidinium iodide (FAI), formamidinium bromide (FABr), methylammonium iodide (MAI), cesium iodide (CsI), lead bromide ($PbBr_2$) and lead iodide ($PbI_2$) with 30% excess of methylammonium chloride (MACl)[17] in a 4:1 (v/v) mixture of N,N-dimethylformamide and dimethyl sulfoxide via a single-step antisolvent spin-coating in an inert glove box followed by subsequent annealing for an hour at 125 °C [18].

To elucidate the dominant failure modes of the PCE from our dataset during long-term dark storage, four representative scenarios were identified based on their distinct degradation fingerprints (Figure 1). All the parameters are normalized to their initial values for fresh devices; for series resistance ($R_s$) and hysteresis index ($HI$), a penalty-based scaling is applied where a decrease toward the center represents a loss in device quality (an increase in absolute $R_s$ or $HI$). Changes in petal shape on the radar diagram indicate specific physical and chemical processes occurring in a PCE. To strengthen the radar observations and provide clearer navigation for the reader, the exact pristine photovoltaic parameters ($PCE_0$, $V_{oc,0}$, $J_{sc,0}$, $FF_0$, $R_{s,0}$, and $R_{sh,0}$) averaged for each degradation scenario with their respective standard deviations are summarized in Table S1 of the Supplementary Information.

Scenario A (high intrinsic stability) represents the upper limit of the studied architecture's durability. A sample from Scenario A maintains 94 % of its initial PCE after 2 years of dark storage. The nearly perfect overlap of the time-step contours (fresh to 2 years) indicates exceptional chemical stability of the perovskite layer and the robustness of the selective contacts. The preservation of $V_{oc}$ and $R_{sh}$ suggests a negligible increase in non-radiative recombination centers and the absence of shunt formation over time.

A sample from Scenario B (shunting and bulk recombination) illustrates a "bulk-driven" failure mode. The radar plot shows a significant contraction, primarily along the $FF$, $R_s$ and $R_{sh}$ axes (retaining only 62 %, 57 %, and 22 %, respectively), while the $V_{oc}$ retained 82 %. The drastic drop in $R_{sh}$ correlates with increased leakage currents, while the $V_{oc}$ and $J_{sc}$ partial losses possibly points to a rising density of deep-level traps within the perovskite lattice and a decrease of photoactive material volume, respectively. In contrast to the "bulk-driven" failure mode, a sample from Scenario C (interface and contact failure) exhibits an asymmetrical "interface-driven" degradation. While the $V_{oc}$ and $J_{sc}$ remain relatively high (83 % and 64 % retention, respectively), the device suffers from a critical expansion of $R_s$ and $R_{sh}$ (quality drops to 41 % and 36 %, respectively) and a subsequent collapse of the FF. It should be noted that the classification of devices into Scenarios A–D is based inherently on the phenomenological analysis of the *J–V* curve profiles. While direct microstructural and phase evidence (such as cross-sectional SEM, XRD, or EDS interface mapping) was not collected for the aged devices, Scenarios B and C exhibit electrophysical signatures highly characteristic of bulk perovskite degradation and interface-dominated recombination decay, respectively. To maintain scientific rigor, these categories should be interpreted as potential degradation pathways suggested by the macroscopic parameters variance rather than definitively proven structural transformations.

A scenario D (light harvesting and charge transport loss) represents a mixed degradation mode dominated by current losses. The primary contraction occurs along the $J_{sc}$ and *FF* axes. This "slimming" of the radar plot, while $V_{oc}$ remains moderately stable, points to a reduction in the effective light-harvesting area or the formation of transport barriers at the charge-selective layers. Such behavior might be caused by partial chemical decomposition of the hybrid perovskite at the interfaces, which leads to charge carrier extraction without shunting and failure of the device.

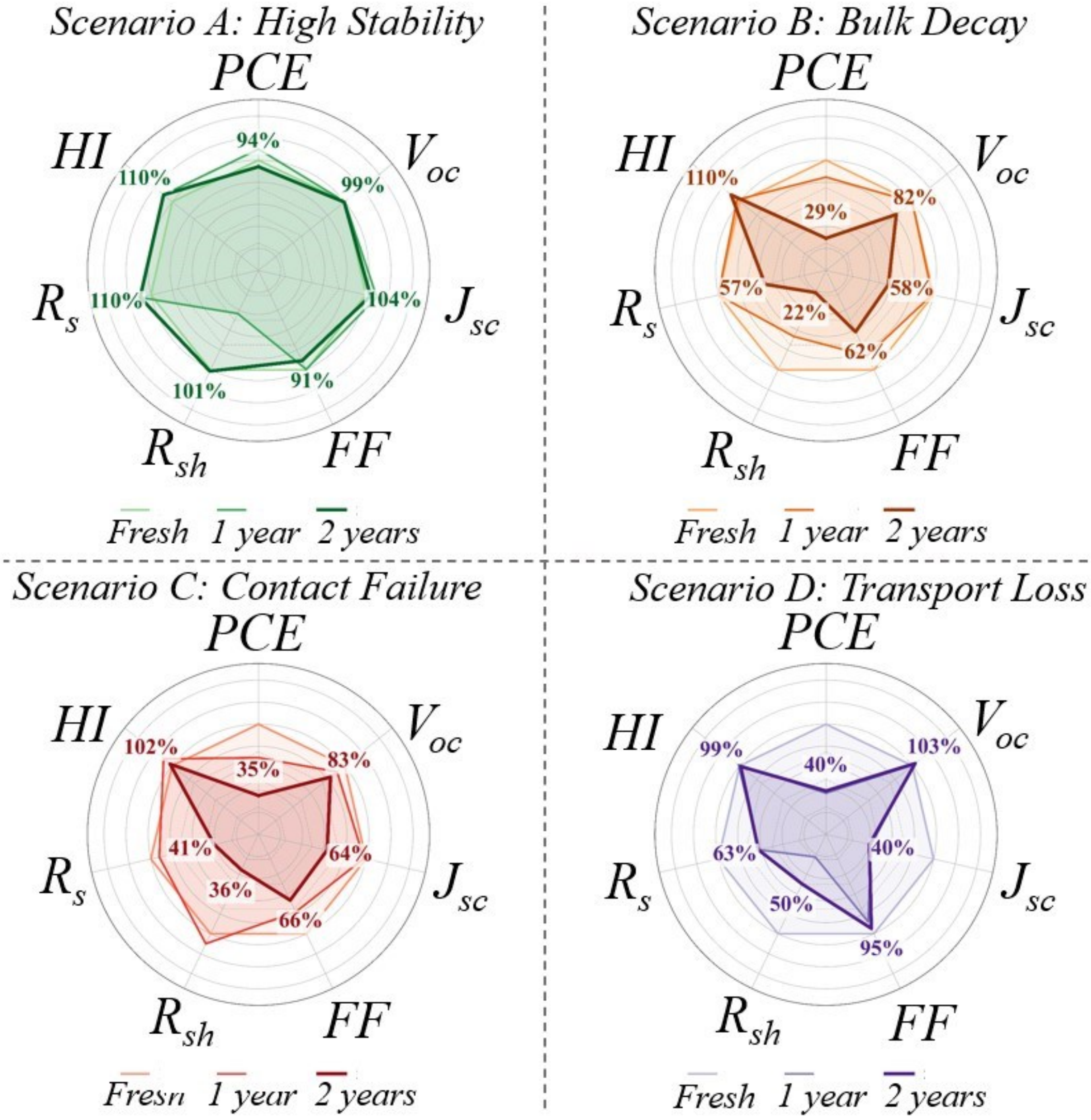

**Figure 1.** Comparative radar plots of perovskite solar cell degradation fingerprints for four representative physical scenarios over a 2-year dark aging under ISOS-D protocol. All the parameters are normalized to their initial values. For series resistance ($R_s$) and hysteresis index (*HI*), an inverse scaling is applied, where proximity to the center indicates degradation (increase in absolute values). Scenario A illustrates superior intrinsic stability; Scenario B highlights signatures characteristic of bulk degradation with significant shunting; Scenario C demonstrates selective contact failure and interfacial resistance growth; Scenario D reflects transport losses and current collection decay. The color gradients from light to dark show the increase in dark storage time of the device: the lightest is a fresh device, the darkest is storage for 2 years.

To quantify the impact of the observed degradation modes on device stability, the average $T_{80}$ lifetime (the time required for the power conversion efficiency to decay to 80 % of its initial value) was calculated for each scenario (Figure 2). The statistical distribution reveals a clear hierarchy of stability, where the degradation pathway is strongly pre-determined by the initial device pristine performance parameters. Scenario A shows the maximum stability, while Scenario B (bulk decay), Scenario C (contact failure) and Scenario D (transport losses) demonstrate significantly reduced lifetimes.

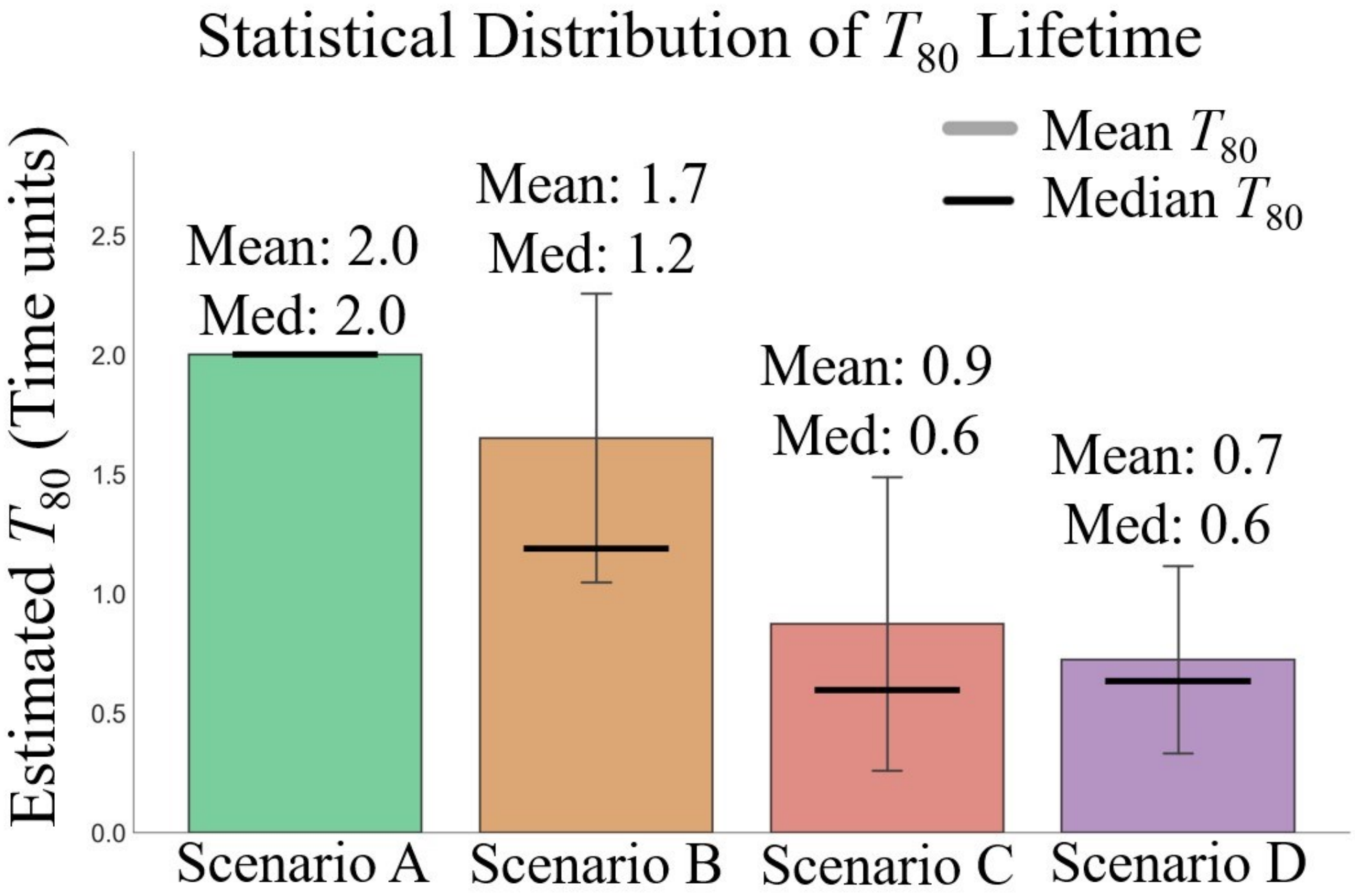

**Figure 2.** Statistical evaluation of PSCs device stability across different degradation modes. The bar chart represents the average estimated lifetime ($T_{80}$) for devices categorized into four distinct degradation scenarios (A–D). Bars represent mean values with error bars corresponding to standard deviation. Horizontal black lines indicate median values for each group. The notable

discrepancy between mean and median values in Scenario B (Bulk Decay) highlights a skewed distribution, attributed to the presence of rapidly degrading samples driven by internal shunting mechanisms.

A key finding of this study is the strong correlation between the initial photovoltaic parameters and the long-term stability of the PSCs. The correlation analysis identified three most valuable predictors of lifetime as the initial $PCE_0$, $V_{oc,0}$, and $FF_0$. The primary predictor of stability is the starting PCE itself. In this terms, its high value is not merely a performance metric but a comprehensive indicator of the overall device integrity. Devices with superior initial power output are significantly more likely to follow Scenario A (high stability), suggesting that the same factors that maximize energy conversion — such as high-quality perovskite crystallization and optimized energy level alignment — also provide a robust barrier against degradation. The initial voltage serves as a direct proxy for the density of non-radiative recombination centers. A high $V_{oc,0}$ indicates that the pristine device has highly passivated interfaces and grain boundaries. Our data shows that devices with lower initial voltage are prone to Scenario B (bulk decay), as pre-existing defect sites at the very beginning likely act as origin for the subsequent chemical decomposition of the perovskite lattice.

As an indicator of the shunt and series resistance balance, the initial FF reflects the efficiency of charge extraction. A high $FF_0$ ensures that charge carriers are effectively removed from the perovskite layer, slowing down electrochemical reactions at the interfaces. Consequently, devices with poor initial FF tend to exhibit rapid transport losses (Scenario D), confirming that the quality of the "pristine" interfaces is a decisive factor for the multi-year durability of the cell.

These initial characteristics effectively act as "health indicators" for the perovskite cells. The statistical evidence suggests that the longevity of a device is often "programmed" during the fabrication stage: a high-quality initial diode configuration ($V_{oc}$ and $FF$) is the most reliable guarantor of long-term resistance to environmental and internal stress.

To identify the most reliable indicators of long-term dark storage stability of our PSCs, we performed a Pearson correlation analysis between the initial photovoltaic parameters ($s_0$) and the estimated $T_{80}$ lifetime. The calculated correlation coefficients ($r$) and their corresponding p-values are summarized in Figure 3.

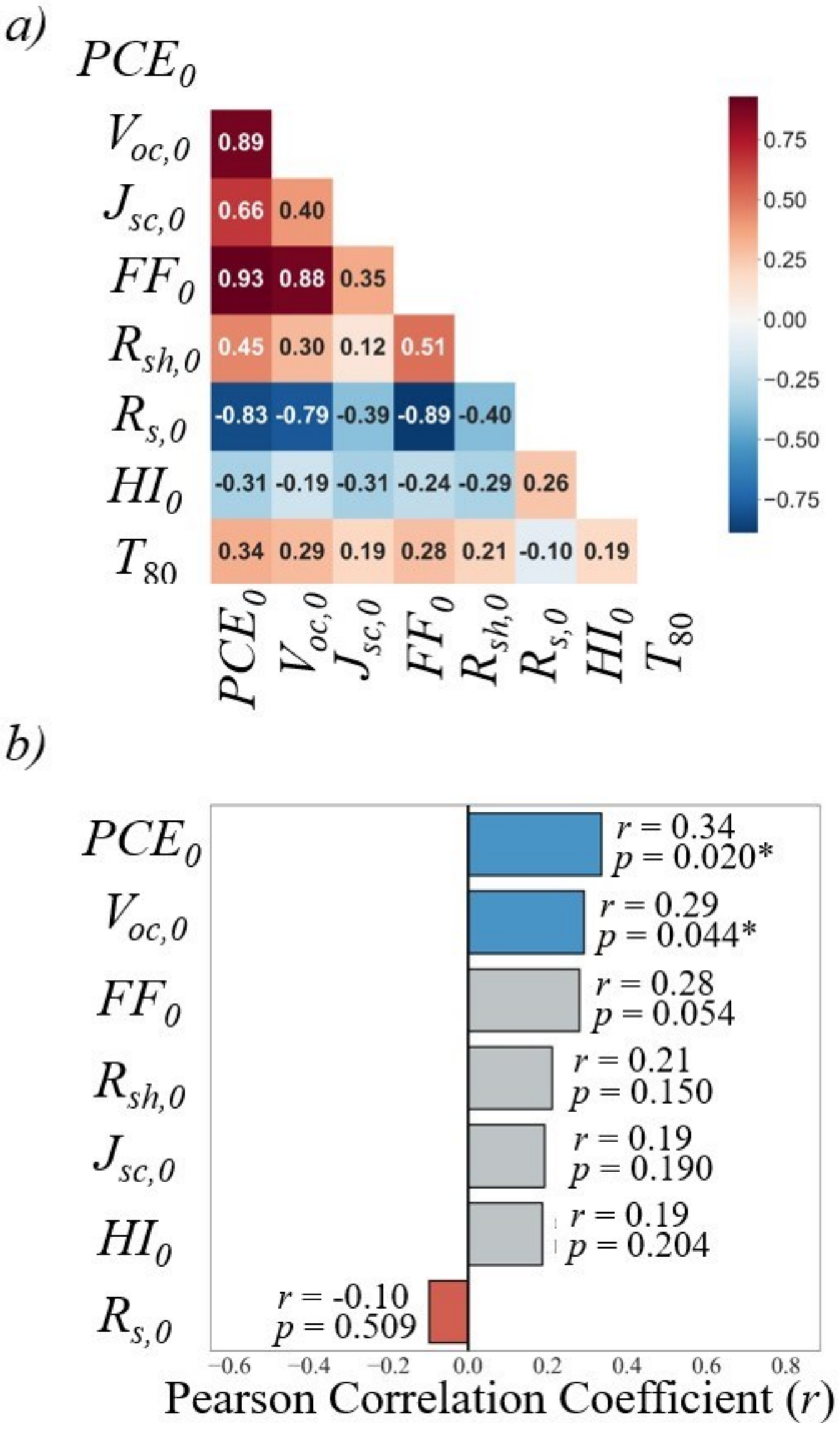

**Figure 3.** Statistical analysis of initial performance parameters as predictors for PSCs device stability. (a) Pearson correlation matrix illustrating the relationship between pristine photovoltaic parameters ($s_0$) and the calculated $T_{80}$ lifetime. (b) Ranking of initial parameters by their Pearson correlation coefficient ($r$). Bars are colored based on statistical significance: blue indicates significant positive correlations ($p < 0.05$), while gray represents parameters with $p > 0.05$. $PCE_0$ and $V_{oc,0}$ exhibit statistically significant positive correlations, identifying them as the primary "health indicators" for long-term stability. The $FF_0$ shows a notable positive trend ($p = 0.054$), whereas $R_{s,0}$ and $HI_0$ lack statistical significance in the current dataset, suggesting that initial perovskite layer quality is a most decisive factor for PSCs lifetime. The weak positive correlation for $HI_0$ is considered non-significant ($p > 0.05$) and is likely a co-dependent trend linked to high initial photovoltage.

The analysis reveals that the initial power conversion efficiency ($PCE_0$) and open-circuit voltage ($V_{oc,0}$) are the only parameters showing a statistically significant positive correlation with device stability ($r=0.34$, $p=0.02$ and $r=0.29$, $p=0.044$, respectively). The significant role of $PCE_0$ as a primary predictor suggests that high initial performance is a direct proxy for overall structural and electronic integrity. More specifically, the strong correlation with $V_{oc,0}$ underscores the critical importance of suppressing non-radiative recombination at the pristine stage; devices with lower initial voltage likely possess a higher density of interfacial defects that act as nuclei for subsequent chemical degradation, leading to the Scenario B (Bulk Decay) observed in our study.

The fill factor ($FF_0$) shows a similar positive trend ($r=0.28$), although its significance level ($p=0.054$) is slightly above the conventional 0.05 threshold. This suggests that while initial charge extraction efficiency and contact quality (related to Scenario C) contribute to stability, their predictive power is secondary to the quality of the perovskite absorber itself (represented by $V_{oc}$). According to our standardized linear regression analysis, the device with the lower initial $V_{oc}$ 1.0 V will degrade faster. Originally, a lower pristine $V_{oc}$ indicates a higher density of trap states and more pronounced non-radiative recombination channels at the interfaces. Over a two-year period, these initial defects accelerate chemical and structural degradation, leading to a rapid drop in performance. Conversely, a high initial $V_{oc,0}$ (1.3 V) reflects excellent interface passivation and high diode quality, which fundamentally predetermines superior long-term stability. Since our "Stability Passport" model includes standardized coefficients (extracted from Figure 3b) to compare the relative impact of different parameters on the same scale, the exact mathematical prediction for the residual $PCE$ metric $\Delta PCE_{radar}$ is expressed as:

$$\Delta PCE_{radar} = 0.29 \times V_{oc,0} + 0.28 \times FF_0 + 0.34 \times PCE_0. \quad (1)$$

Since all coefficients are positive, a device with a lower initial voltage $V_{oc,0} \approx 1.0$ V yields a significantly lower standardized value, mathematically leading to a lower predicted stability profile. In contrast, high-quality devices with $V_{oc,0} \approx 1.3$ V fall into the highly stable cluster, retaining up to 94 % of their initial efficiency.

Interestingly, other parameters such as shunt resistance ($R_{sh,0}$), short-circuit current ($J_{sc,0}$), and hysteresis index ($HI_0$) exhibited weak correlations with $p$-values significantly exceeding 0.05. In particular, the positive sign for $HI_0$ and the negative sign for series resistance ($R_{s,0}$, $r=-0.10$, $p=0.51$) align with physical expectations but lack statistical confidence in this dataset. These results imply that for the studied architecture, the "death" of the PSC is primarily programmed by its initial "electronic health" — specifically the quality of its diode characteristics ($V_{oc}$) — rather than by parasitic resistances or early-stage ionic instability.

The positive correlation coefficient for the initial hysteresis index ($HI_0$, $r$=0.19) appears counterintuitive, as hysteresis is typically associated with ionic instability. However, in our dataset, this trend is likely an indirect (concomitant) correlation. Higher $HI_0$ values were predominantly observed in devices with superior initial $V_{oc}$ and *PCE*. This suggests that in the pristine state, the presence of minor ionic displacement (reflected by $HI_0$) is overshadowed by the high quality of the perovskite absorber and its well-passivated interfaces, which are the primary drivers of stability. Furthermore, the high p-value (0.20) indicates that this correlation is not statistically significant, suggesting that initial hysteresis, within the observed range, does not act as a decisive degradation precursor for this specific cell architecture.

To elucidate the relative impact of pristine photovoltaic characteristics on device long time stability, an exploratory multiple linear regression analysis was performed. Owing to a low coefficient of determination ($R^2 = 0.166$), which underscores that long-term degradation kinetics are predominantly governed by stochastic pathways rather than deterministic initial states, this model is positioned exclusively as a qualitative screening tool rather than a predictive framework for exact lifetime quantification. Consequently, the formal regression formalism along with its statistical boundary conditions has been relegated to the Supplementary Information. While the low value of $R^2$ might appear modest from a purely mathematical perspective, it carries significant physical implications in the context of perovskite stability: 1) Stochastic nature of degradation. The low $R^2$ indicates that only approximately 18 % of the variance in $T_{80}$ is "pre-programmed" by the initial *J-V* characteristics. This confirms that degradation is a predominantly stochastic process, governed by factors that evolve during aging. 2) Qualitative vs. quantitative prediction. Despite the low $R^2$, the model correctly identifies the tendency and relative weight of the primary stability descriptors. This makes the "Stability Passport" a reliable tool for qualitative screening and ranking of PSC devices. 3) In the context of encapsulated devices, this moderate $R^2$ value carries profound physical implications. Unlike unencapsulated cells, where degradation is often dominated by rapid, extrinsic moisture ingress, our encapsulated devices are shielded from the atmosphere. Consequently, the low $R^2$ highlights that even when external stressors are minimized, the degradation kinetics remain governed by intrinsic processes. These may include localized ion migration, the formation of interfacial voids, or microscopic strain relaxation within the perovskite lattice. The fact that $V_{oc,0}$ remains the dominant predictor even under encapsulation confirms that the initial quality of the perovskite interfaces is the primary parameter of the PSC devices stability.

To ensure reproducibility of the multiparameter diagnostic workflow, the data processing, normalization, and discrete time-step radar plot visualization were executed using a custom-developed Python automated pipeline, which is openly available and archived in the permanent repository [19].

To summarize, we have established a robust approach for evaluating and predicting the long-term stability of PSC devices. Our results demonstrate that even under encapsulation, the device stability is not infinite but is governed by internal electrochemical and physical chemical processes that are "pre-programmed" at the moment of device fabrication. Using the novel radar-chart "fingerprinting" approach, we visualized the multi-parameter evolution of the PSCs, identifying four distinct failure scenarios. These physical observations were formalized into a machine learning stability passport**.** The model confirms that the initial open-circuit voltage ($V_{oc,0}$) and $PCE_0$ are the dominant predictors of lifetime. This implies that the initial electronic quality of the perovskite-contact interfaces determines the encapsulated device stability. The model also highlights the stochastic nature of intrinsic degradation (e.g., localized ion migration or interfacial void growth). However, the identified correlation between pristine state and stability remains the most reliable tool for high-throughput screening. This study provides a definitive framework for predicting the shelf-life of PSC devices.

## Acknowledgments

*This work was financially supported by the Russian Science Foundation (grant no. 24-73-00308). Authors thank Lomonosov Moscow State University Program of Development in part of use of Vacuum thermal evaporation unit.*

# Graphical abstract

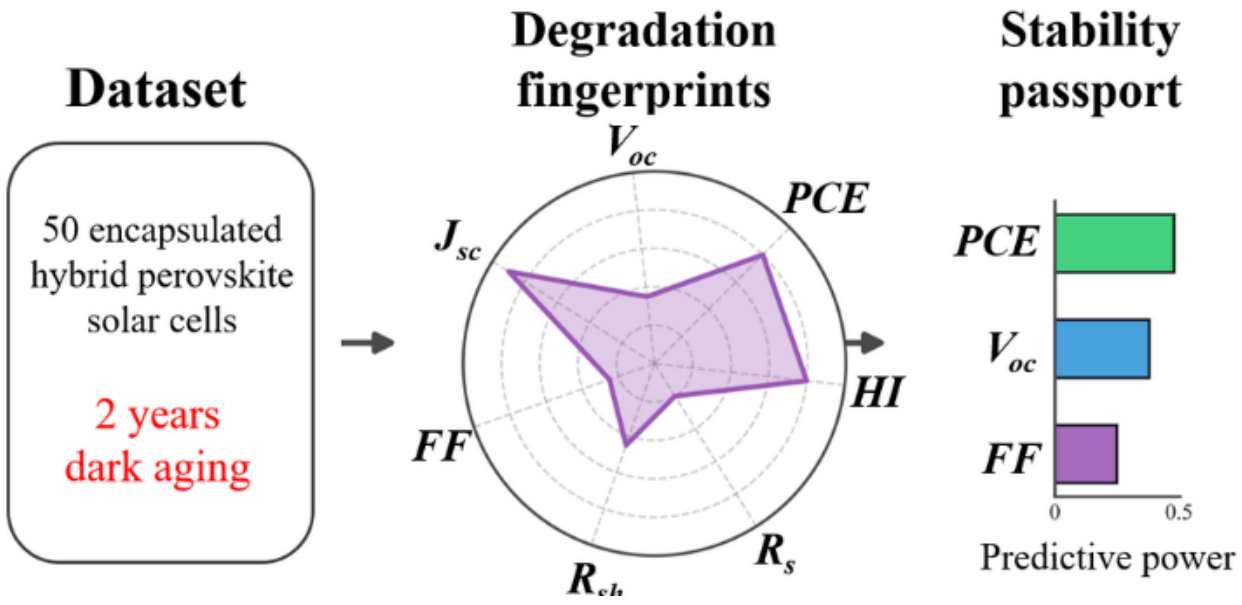